\documentclass[fleqn,usenatbib]{mnras}

\usepackage{newtxtext,newtxmath}

\usepackage[T1]{fontenc}

\DeclareRobustCommand{\VAN}[3]{#2}
\let\VANthebibliography\thebibliography
\def\thebibliography{\DeclareRobustCommand{\VAN}[3]{##3}\VANthebibliography}

\usepackage{graphicx}	
\usepackage{amsmath}	
\usepackage{hyperref}
\usepackage{xspace}

\setcitestyle{notesep={ }}

\newcommand{\targetnameA}{TIC~393229954}
\newcommand{\hoststarA}{\targetnameA\xspace}
\newcommand{\planetA}{\targetnameA~b\xspace}

\newcommand{\targetnameB}{TIC~155947147}
\newcommand{\hoststarB}{\targetnameB\xspace}
\newcommand{\planetB}{\targetnameB~b\xspace}

\newcommand{\planets}{\targetnameA~b and \targetnameB~b\xspace}

\title[]{Two Space Telescopes, Three Detection Methods, and a Pair of Transiting Brown Dwarfs on Eccentric 100-Day Orbits}

\author[]{
Juan I.\ Espinoza-Retamal,$^{1}$\thanks{Email: jiespinozar@princeton.edu}\thanks{51 Pegasi b Fellow}
Caleb Lammers,$^{1}$
Joshua N.\ Winn$^{1}$
\\
$^{1}$Department of Astrophysical Sciences, Princeton University, 4 Ivy Lane, Princeton, NJ 08540, USA
}

\date{Accepted XXX. Received YYY; in original form ZZZ}
\pubyear{\the\year{}}

\begin{document}
\label{firstpage}
\pagerange{\pageref{firstpage}--\pageref{lastpage}}
\maketitle

\begin{abstract}

Transiting brown dwarfs on wide orbits offer opportunities
to study substellar evolution without much interference
from stellar irradiation and tidal dissipation.
Although wider orbits make it harder to
detect and confirm transiting companions,
the task has been simplified by the synergy between
the \textit{TESS} and \textit{Gaia} surveys.
Here, we report the discovery of two transiting
brown dwarfs based on \textit{TESS} photometry,
\textit{Gaia} astrometry, and \textit{Gaia} radial velocities (RVs).
The new objects, TIC\,393229954\,b and TIC\,155947147\,b,
have orbital periods of 108 and 86 days,
masses of $59.0^{+8.0}_{-7.2}$ and $63.9^{+5.0}_{-4.7}\,M_{\rm Jup}$, respectively,
and eccentricities near 0.68.
For TIC\,393229954\,b, the \textit{Gaia} astrometry singled
out one of ten orbital periods that were consistent
with two previously reported transits.
For TIC\,155947147\,b, only a single transit has
been observed, but the
astrometry shows an 86-day periodicity and the combination
of astrometry and RVs correctly predicts
the transit time to within two days.
These discoveries increase from three to five
the number of known transiting brown dwarfs (23--80~$M_{\rm Jup}$)
orbiting AFGK stars with semimajor axes
exceeding 80 stellar radii.

\end{abstract}


\section{Introduction}\label{sec:introduction}

Brown dwarfs (BDs) cool and contract throughout their lives \citep{ChabrierBaraffe2000}.
Transiting BDs offer valuable opportunities to test our
understanding of this process, because we can measure
their masses and radii and obtain independent
estimates of their ages from the properties of their 
host stars \citep[e.g.,][]{Anderson2011,Moutou2013,Carmichael2021}. They 
also offer opportunities to investigate their dynamical histories through measurements of stellar obliquities \citep[e.g.,][]{FerreiraDosSantos2024, Doyle2025, Vowell2026} and to study their atmospheres through observations
of secondary eclipses \citep[e.g.,][]{Beatty2017, Frost2024}.

Ideally, for testing substellar evolutionary models,
we would use BDs with orbits wide enough to avoid
the complications of external heating from the host
star and internal heating from tidal dissipation.
Avoiding tidal dissipation also allows the orbital
parameters, especially the eccentricity, to preserve
information about the system's earlier dynamical
evolution.

Unfortunately, the wider the orbit, the less likely
we are to observe a transit, and the longer we must
wait to observe the next one. 
This helps to explain why the known population of transiting BDs is dominated by short-period companions, with only a handful having
orbital periods longer than 100~days
\citep{Subjak2026, HewittCarmichael2026}.
For such long periods,
the Transiting Exoplanet Survey Satellite
(\textit{TESS}; \citealt{Ricker2015,Ricker2026}),
currently the main source of
new detections, often observes only
a single transit.
Even when two transits are observed,
it is often unknown how many intervening
transits occurred during
the long gaps in \textit{TESS}'s time
coverage, leaving multiple possibilities
for the orbital period
\citep[e.g.,][]{Hawthorn2024}.

Fortunately, the wider the orbit, the
larger the astrometric displacement of the host star.
The fourth data release (DR4) of the \textit{Gaia} mission \citep{Gaia,GaiaDR4} provides, for the first time, time-series astrometry \citep{Hernandez2026}. For a subset of stars, time-series radial velocities (RVs) are also available \citep{Blomme2026}. 
Thus, we can now bring three
complementary techniques to bear
on the discovery and characterization
of transiting companions in relatively
wide orbits, using publicly available
space-based data \citep[e.g.,][]{Mireles2026}.

In this Letter, we report the discovery of two transiting BDs on eccentric orbits with periods of 108 and 86~days. 
For \planetA, \citet{Hawthorn2024} previously identified two transits separated by 758 days.
We show that \textit{Gaia} astrometry singles
out one of the ten possible orbital periods
that were consistent with the available
data, and that this period is confirmed
by a third transit that we identified
in more recent \textit{TESS} data.
For \hoststarB, the TESS Single Transit Planet Candidate Working Group previously identified a single transit.
We show that this transit was produced by the companion whose astrometric orbit was reported in the \textit{Gaia} DR4 non-single-star (NSS) catalog. In both cases,
the combination of \textit{TESS} photometry,
Gaia astrometry, and Gaia RVs
allows us to determine the companions'
masses, radii, eccentricities, and three-dimensional orbits, without any
dedicated ground-based follow-up
observations.

\section{Observations}\label{sec:data}

\subsection{TESS photometry}\label{sec:tess}

\textit{TESS} observed \hoststarA in seven sectors between 2018 and 2026, and \hoststarB in six sectors between 2019 and 2024. We retrieved the light curves from the Mikulski Archive for Space Telescopes (MAST). With one
exception, we used the light curves produced by the 
Science Processing Operations Center (SPOC) pipeline \citep{Jenkins2016,Caldwell2020}, using the PDCSAP method
for detrending.

For \hoststarA, the available light curves have cadences
of 1800~s (Sectors~5, 6, and~7), 600~s (Sectors~32 and~33),
and 120~s (Sector~87). For Sector 98, we used
the 200~s light curve produced by the Quick-Look Pipeline \citep{Huang2020}.
Three transits are apparent in the light curves, one each in
Sectors~5, 33, and~98.

For \hoststarB, the available light curves have cadences
of 1800~s (Sectors~16, 23, and~24), 120~s (Sectors~50 and~51),
and 200~s (Sector~77).
There is a single unambiguous transit in Sector 24.
At the beginning of Sector 50, the light curve shows a possible
transit egress, but with a morphology that depends on the method
of photometric extraction.  
We excluded the initial segment of Sector 50 in
our primary analysis.

For both stars, we discarded data flagged
as unreliable or associated with invalid fluxes or
uncertainties, and we normalized the light curve from
each sector by its median flux. 

\subsection{Gaia astrometry and radial velocities}\label{sec:gaia}

We retrieved the epoch astrometry and RVs from the Gaia DR4 archive \citep{GaiaDR4}. The observations span the interval
from November 2014 to January 2020.

Each time a star crossed one of Gaia's two fields of view, its position
along the scan direction was measured by a succession of CCDs.
We retained the individual CCD measurements
that were used in \textit{Gaia}'s global astrometric solution,
excluding those from the Sky Mapper.
Within each field-of-view crossing, we iteratively rejected measurements that differed from the median along-scan position by more than 
five times their reported uncertainty. 
We then computed the inverse-variance-weighted mean position
and its uncertainty, assuming independent errors.
For \hoststarA and \hoststarB, respectively, the result was
a time series of 84 and 91 astrometric data points, with median
uncertainties of $26.5$ and $26.1\,\mu$as.

Gaia's Radial Velocity Spectrometer (RVS) provided 46 and 39 valid epoch RVs for \hoststarA and \hoststarB, with median uncertainties of $2.44$ and $1.60\,\mathrm{km\,s^{-1}}$, respectively.
For each star, six of the RV measurements were based in part
on CCD spectra that required deblending from the spectrum of
a neighboring star \citep{Seabroke2026}. For our primary
analysis, we retained all valid RVs but also repeated the joint fits excluding the six measurements affected by spectral deblending in each system as a robustness check.

\begin{table}
\centering
\caption{Properties of the two host stars and their transiting brown dwarfs.}
\label{tab:parameters}
\small
\setlength{\tabcolsep}{2.4pt}
\begin{tabular}{@{}lrr@{}}
\hline
Parameter & TIC~393229954 & TIC~155947147 \\
\hline
\multicolumn{3}{@{}l}{\textit{Host star}} \\
\hline
TIC ID & 393229954 & 155947147 \\
Gaia DR4 ID & 4795950629505730304 & 1393703422831117824 \\
RA (J2000) & $05^{\rm h}46^{\rm m}58.77^{\rm s}$ & $15^{\rm h}09^{\rm m}10.67^{\rm s}$ \\
Dec (J2000) & $-46^\circ42'42.7''$ & $+43^\circ51'35.7''$ \\
$G$ (mag) & $12.26448\pm0.00005$ & $12.11375\pm0.00006$ \\
$V$ (mag) & $12.45\pm0.05$ & $12.29\pm0.07$ \\
$T_{\rm eff}$ (K) & $5492^{+60}_{-57}$ & $5294^{+58}_{-47}$ \\
$\log g_\star$ (cgs) & $4.425^{+0.019}_{-0.012}$ & $4.482^{+0.022}_{-0.021}$ \\
$[\mathrm{M/H}]$ (dex) & $-0.13^{+0.09}_{-0.08}$ & $0.28\pm0.09$ \\
$\varpi$ (mas) & $3.7739\pm0.0047$ & $4.3923\pm0.0048$ \\
$M_\star$ ($\mathrm{M}_\odot$) & $0.848^{+0.030}_{-0.020}$ & $0.935^{+0.037}_{-0.035}$ \\
$R_\star$ ($\mathrm{R}_\odot$) & $0.933\pm0.008$ & $0.919\pm0.008$ \\
$\rho_\star$ (g cm$^{-3}$) & $1.47^{+0.07}_{-0.05}$ & $1.70^{+0.10}_{-0.09}$ \\
Age (Gyr) & $11.7^{+1.5}_{-2.3}$ & $6.8\pm2.9$ \\
\hline
\multicolumn{3}{@{}l}{\textit{Brown dwarf}} \\
\hline
$P$ (d) & $108.25051^{+0.00012}_{-0.00013}$ & $85.647^{+0.076}_{-0.069}$ \\
$T_{\rm c}$ (BTJD) & $1446.7986\pm0.0016$ & $1979.1590^{+0.0022}_{-0.0024}$ \\
$e$ & $0.684^{+0.068}_{-0.090}$ & $0.674^{+0.035}_{-0.039}$ \\
$\omega_\star$ (deg) & $109.7^{+6.3}_{-5.5}$ & $197.5^{+5.0}_{-5.1}$ \\
$\Omega_\star$ (deg) & $27.0\pm4.6$ & $80.9^{+4.0}_{-3.8}$ \\
$i$ (deg), $i<90^\circ$ & $88.50^{+0.23}_{-0.26}$ & $89.02^{+0.10}_{-0.14}$ \\
$i$ (deg), $i>90^\circ$ & $91.49^{+0.26}_{-0.23}$ & $90.99^{+0.15}_{-0.10}$ \\
$K_\star$ (km s$^{-1}$) & $3.68^{+0.86}_{-0.70}$ & $4.00^{+0.41}_{-0.37}$ \\
$\alpha_{\rm phot}$ ($\mu$as) & $100.7^{+13.1}_{-11.8}$ & $102.2^{+7.2}_{-6.9}$ \\
$a$ (au) & $0.430^{+0.005}_{-0.003}$ & $0.380\pm0.005$ \\
$a/R_\star$ & $99.1^{+1.6}_{-1.1}$ & $88.8^{+1.7}_{-1.6}$ \\
$a(1-e)$ (au) & $0.136^{+0.038}_{-0.029}$ & $0.124^{+0.015}_{-0.014}$ \\
$M_{\rm b}$ ($\mathrm{M}_{\rm Jup}$) & $59.0^{+8.0}_{-7.2}$ & $63.9^{+5.0}_{-4.7}$ \\
$R_{\rm b}$ ($\mathrm{R}_{\rm Jup}$) & $0.799^{+0.097}_{-0.052}$ & $1.74^{+1.32}_{-0.62}$ \\
$R_{\rm b}/R_\star$ & $0.0880^{+0.0106}_{-0.0057}$ & $0.194^{+0.148}_{-0.069}$ \\
$b$ & $0.847^{+0.060}_{-0.078}$ & $1.04^{+0.17}_{-0.10}$ \\
$T_{14}$ (h) & $2.54^{+0.18}_{-0.16}$ & $4.06^{+0.25}_{-0.23}$ \\
\hline
\end{tabular}
\par\smallskip
\begin{minipage}{\columnwidth}\footnotesize
Note---We report posterior medians and central 68\% credible intervals. The brown dwarf companions are assumed to be dark. $T_{\rm c}$ is the mid-transit time in Sector~5 for TIC~393229954~b and Sector~24 for TIC~155947147~b, in $\mathrm{BJD}_{\mathrm{TDB}}-2457000$. Both $\omega_\star$ and $\Omega_\star$ refer to the stellar reflex orbit, with $\Omega_\star$ measured east of north. We report $i$ separately for each inclination branch.
\end{minipage}
\end{table}

\section{Stellar characterization}\label{sec:stellar}

We determined the properties of both host stars following an approach similar to that of \citet{Tas2026}. We adopted the calibrated effective temperatures and metallicities from the \textit{Gaia} DR4 GSP-Spec pipeline \citep{Palicio2026}, adding 100~K and 0.10~dex in quadrature to their respective uncertainties to account for possible systematic errors \citep[see, e.g.,][]{Tayar2022}. The resulting spectroscopic constraints were $T_{\rm eff}=5365\pm111$~K and $[\mathrm{M/H}]=-0.16\pm0.12$~dex for \hoststarA, and $T_{\rm eff}=5177\pm105$~K and $[\mathrm{M/H}]=0.29\pm0.10$~dex for \hoststarB.

We jointly fitted the broadband photometry, spectroscopic constraints, and \textit{Gaia} parallaxes using the MESA Isochrones and Stellar Tracks \citep[MIST;][]{Dotter2016,Choi2016}. For each stellar model, we used the predicted effective temperature, surface gravity, metallicity, and radius to compute synthetic fluxes with \texttt{ARIADNE} \citep{VinesJenkins2022}. We combined photometry from 
APASS ($B$ and $V$; \citealt{APASS}), 
\textit{Gaia} DR2 ($G$, $G_{\rm BP}$, and $G_{\rm RP}$),
2MASS ($JHK_s$; \citealt{2MASS}),
and WISE ($W1$ and $W2$; \citealt{Wright2010}).
We assigned equal prior probabilities to four
stellar atmosphere models (PHOENIX v2, BT-Settl, Kurucz, and Castelli \& Kurucz) and marginalized over the choice of model.
We adopted the extinction law of \citet{Fitzpatrick1999}, 
with $R_V=3.1$ and a uniform prior on $A_V$ between 0 and 0.18~mag. 

Both hosts are
mature main-sequence stars slightly less massive than the Sun.
Table~\ref{tab:parameters} summarizes their properties.

\begin{figure*}
\centering
\includegraphics[width=\textwidth]{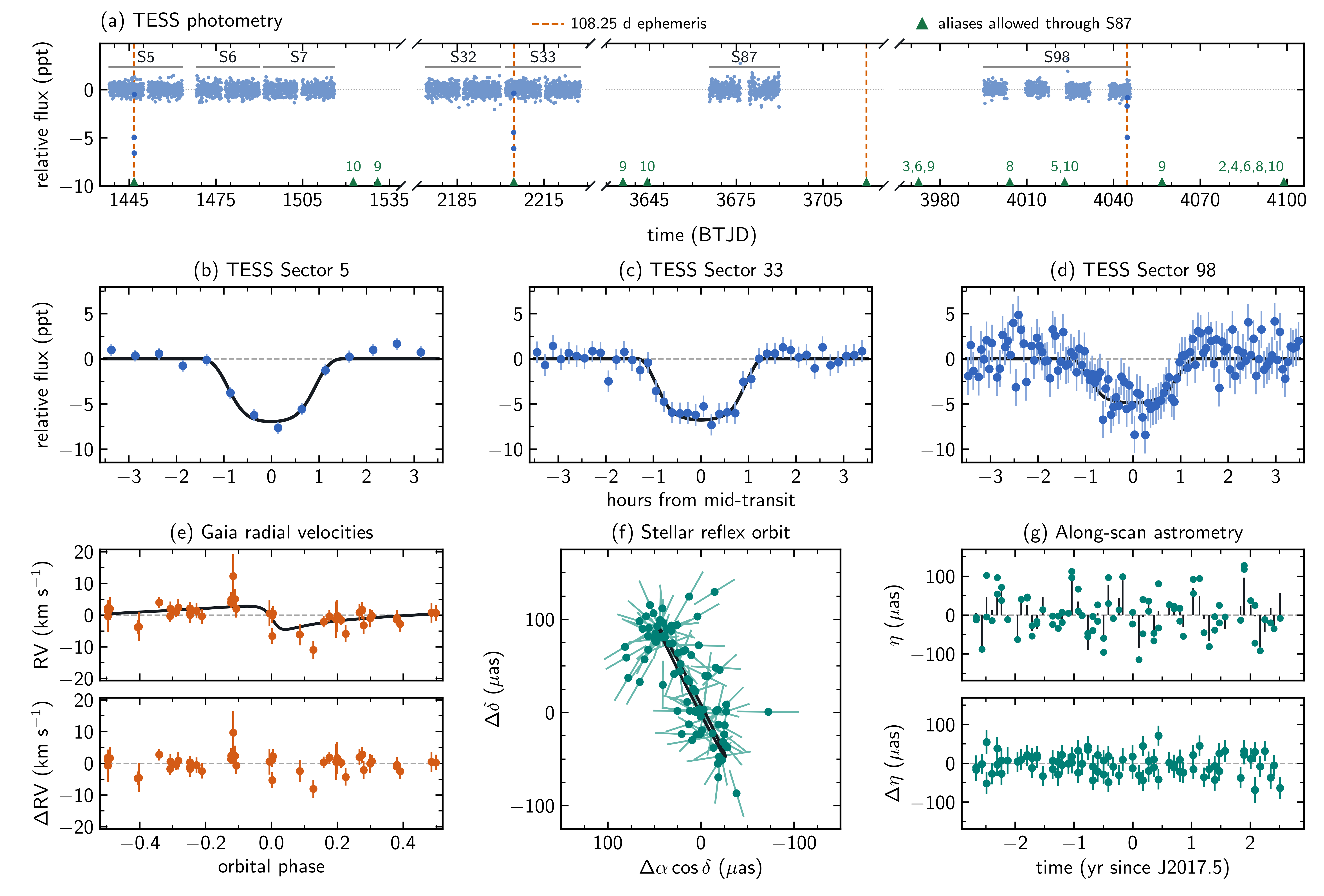}
\vspace{-0.5cm}
\caption{
Observations of TIC~393229954~b.
(a) Hourly flux averages of \textit{TESS} data.
Orange dashed lines mark transit times predicted by the adopted
108.25-d ephemeris.
Green triangles indicate transit times predicted by alternative ephemerides
consistent with the first two observed transits; the labels give
the assumed number $N$ of orbital cycles between the first and second
transits.
(b--d) Expanded views of the three transits and the
best-fitting model.
(e) Phase-folded \textit{Gaia} RVs and best-fit model; the
transit is at zero phase.
(f) Sky-projected stellar reflex orbit, reconstructed by displacing the predicted sky positions along the Gaia scan directions by the corresponding astrometric residuals.
(g) \textit{Gaia} along-scan astrometry,
after subtracting contributions from parallax and proper motion.
}
\label{fig:tic393229954}
\end{figure*}

\section{Independent orbital constraints}\label{sec:independent_fits}

\subsection{TESS photometry}
\label{subsec:tess_fit}

The two transits of \planetA reported by \citet{Hawthorn2024} were separated by $\Delta t=757.75215$~days.
Consequently, the possible orbital periods are
$P_N=\Delta t/N$, where $N$ is the number of orbits that elapsed
between the two observed transits.
After excluding periods that would have led to additional transits
being detected by \textit{TESS} prior to Sector~98, 
there remained ten possibilities, ranging from 75.8 to 757.8~days (Figure~\ref{fig:tic393229954}a). 

The third transit, which we identified in Sector~98, about five
years after the second transit, resolves
the ambiguity. Only one of the ten possible periods
($N=7$, $P=108.2503$~days) predicts a transit
anywhere near the observed time, and the prediction
agrees with the observed mid-transit time to within 6.2~min.
The three observed transits are therefore separated by 7 and 17 orbital cycles.

\begin{figure*}
\centering
\includegraphics[width=\textwidth]{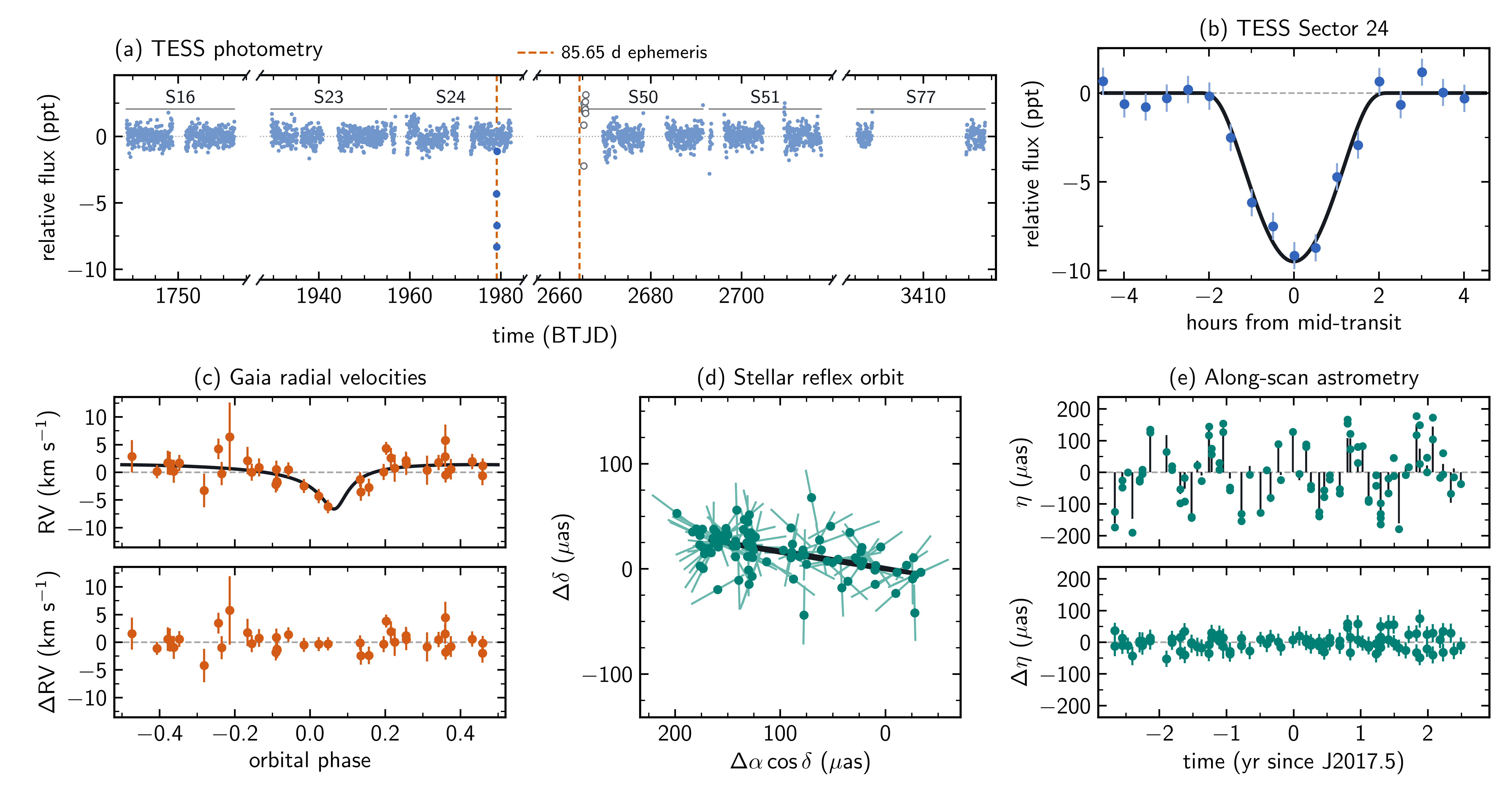}
\vspace{-0.5cm}
\caption{Observations of TIC~155947147~b.
(a) Hourly flux averages of \textit{TESS} data. 
Orange dashed lines mark transit times predicted by the adopted 85.65-d ephemeris.
One of the predicted mid-transit times falls $0.94\pm0.60$~d before the first plotted Sector~50 exposure. Open grey points at the start of that sector were excluded from the joint fit. 
(b) The single secure \textit{TESS} transit, observed in Sector~24 (blue), along with the best-fit model (black line). 
(c–e) Gaia radial velocities, sky-projected stellar reflex orbit, and along-scan astrometry, respectively, using the same conventions as in Figure~\ref{fig:tic393229954}.
}
\label{fig:tic155947147}
\end{figure*}

For \hoststarB, we did not identify any
transits beyond the previously
reported event in Sector~24 (Figure~\ref{fig:tic155947147}a,b),
which has a duration of $3.99^{+0.28}_{-0.32}$~h and a depth of $8.84\pm0.54$~parts per thousand.
An eclipse of the nearest cataloged neighbor ($30.4$~arcsec away) could reproduce this depth but would cause a centroid shift of $9.9$~millipixels, given the \textit{TESS} pixel response function and our photometric aperture. Fitting the transit profile to the flux-weighted centroids yielded $(\Delta x,\Delta y)=(-0.30\pm0.33,+0.53\pm0.32)$~millipixels, strongly disfavoring this scenario.
The absence of additional transits constrains the orbital period to $P>35.6$~days, although the \textit{TESS} observations alone
leave it otherwise poorly constrained.

\subsection{Gaia astrometry}\label{sec:gaia_astrometry_fit}

We identified both companions in
a systematic search for astrometric orbital
motion among stars exhibiting single or widely separated \textit{TESS} transits. 
Using the periodogram-based search implemented in  \texttt{gaiamockplus} \citep{El-Badry2024,Lammers2026}, we found prominent signals at
periods of 108.3 and 85.7~days
for
\hoststarA and \hoststarB, respectively.
The corresponding improvements in
$\chi^2$ relative to the standard five-parameter astrometric model 
were $143.7$ and $229.0$.

To characterize these signals further,
we performed a Bayesian analysis using \texttt{romeo} \citep{Espinoza-Retamal2026}. We compared three astrometric
models: 
the standard five-parameter astrometric model,
an extension allowing for 
constant acceleration in each sky coordinate,
and an extension allowing for
a Keplerian orbit.
All three models included an additional astrometric jitter term.
For the Keplerian model, we
adopted a log-uniform prior on the orbital period between 1 and $10^4$~days, an isotropic prior on the orbital orientation, and a uniform prior on eccentricity between 0 and 0.98. We computed posterior distributions and Bayesian evidences ($\log Z$) using \texttt{dynesty} \citep{Speagle2020}.

For \hoststarA, fitting the astrometry alone
gave $P=108.06^{+0.38}_{-0.40}$~days, singling
out the $N=7$ solution described in
Section~\ref{subsec:tess_fit}.
No orbital solution for this star
appears in the \textit{Gaia}
DR4 NSS
catalog.
For \hoststarB, the astrometry-only
fit gave $P=85.58^{+0.15}_{-0.17}$~days, consistent with the entry in the NSS
catalog.
In both cases, the Keplerian model
is strongly favored over the five-parameter and constant-acceleration models, by
$\Delta\log Z=24.6$ and $29.3$ for \hoststarA, and $37.3$ and $39.9$ for \hoststarB.

\subsection{Gaia radial velocities}
\label{subsec:Gaia_RVs_fit}

We independently searched the Gaia RVs
for periodic signals.
We computed generalized Lomb--Scargle periodograms including the first harmonic \citep{Baluev2009}. For \hoststarA, the two highest peaks occur at 1.59 and 107.2~days, whereas for \hoststarB the two highest peaks occur at 85.24 and 1.19~days.
Thus, in both cases, there are prominent peaks
at periods close to those inferred
from the astrometric data alone.
We compared a constant-RV model with a single Keplerian model, allowing for an additional white-noise component in both cases.
We adopted the same priors on period and
eccentricity as in the astrometric analysis.
Although the posterior distributions
for the orbital periods are localized near 108 and 85.5~days, 
respectively, the RV data alone provide
only marginal evidence for orbital
motion ($\Delta\log Z=0.89$ and $1.02$).

\subsection{Consistency checks}

An advantage of having detected
the companions in three different ways
is that we can use two of
the datasets to make predictions
about the third.

First, we jointly fitted the \textit{Gaia} astrometry and RVs without using any information from \textit{TESS}. 
Although the \textit{Gaia} data alone cannot establish whether either companion transits,
they can be used to predict the times of inferior conjunction. All four of the observed
transits occurred within the respective
68\% credible intervals of the predicted conjunction times. 
For \hoststarA, the predicted time 
in Sector 98 is
$\mathrm{BTJD}=4041.3^{+8.6}_{-9.4}$, only 3.5~days earlier than observed,
despite the passage of six years since the
final DR4 observation.
For \hoststarB, the predicted time
in Sector 24 is $\mathrm{BTJD}=1977.6^{+3.3}_{-3.7}$,
which is 1.6~days earlier than observed.\footnote{BTJD is the Barycentric {\it TESS} Julian Date, defined as BJD~$-~2{,}457{,}000$.}

Next, we jointly fitted the \textit{Gaia} astrometry and \textit{TESS} photometry without using the RVs. 
The resulting orbital solutions predict
RV semiamplitudes of $3.30^{+1.75}_{-0.75}$
and $3.94^{+0.55}_{-0.45}\,\mathrm{km\,s^{-1}}$
for \hoststarA and \hoststarB, respectively,
in good agreement with the RV-only values
of $3.35^{+1.25}_{-0.88}$
and
$3.89^{+1.30}_{-0.86}\,\mathrm{km\,s^{-1}}$.
As a more stringent test, we compared the
predicted and observed RVs at each epoch.
For \hoststarA, replacing a constant
velocity with the predicted RV variations
reduced $\chi^2$ from 71.6 to 42.5.
For \hoststarB, the corresponding
reduction was from 96.0 to 37.8.
Thus, although the RVs alone provided
only marginal evidence for orbital motion
when searching a wide range of periods,
they strongly corroborate
the orbits inferred from astrometry
and transits.

\begin{figure}
\centering
\includegraphics[width=\columnwidth]{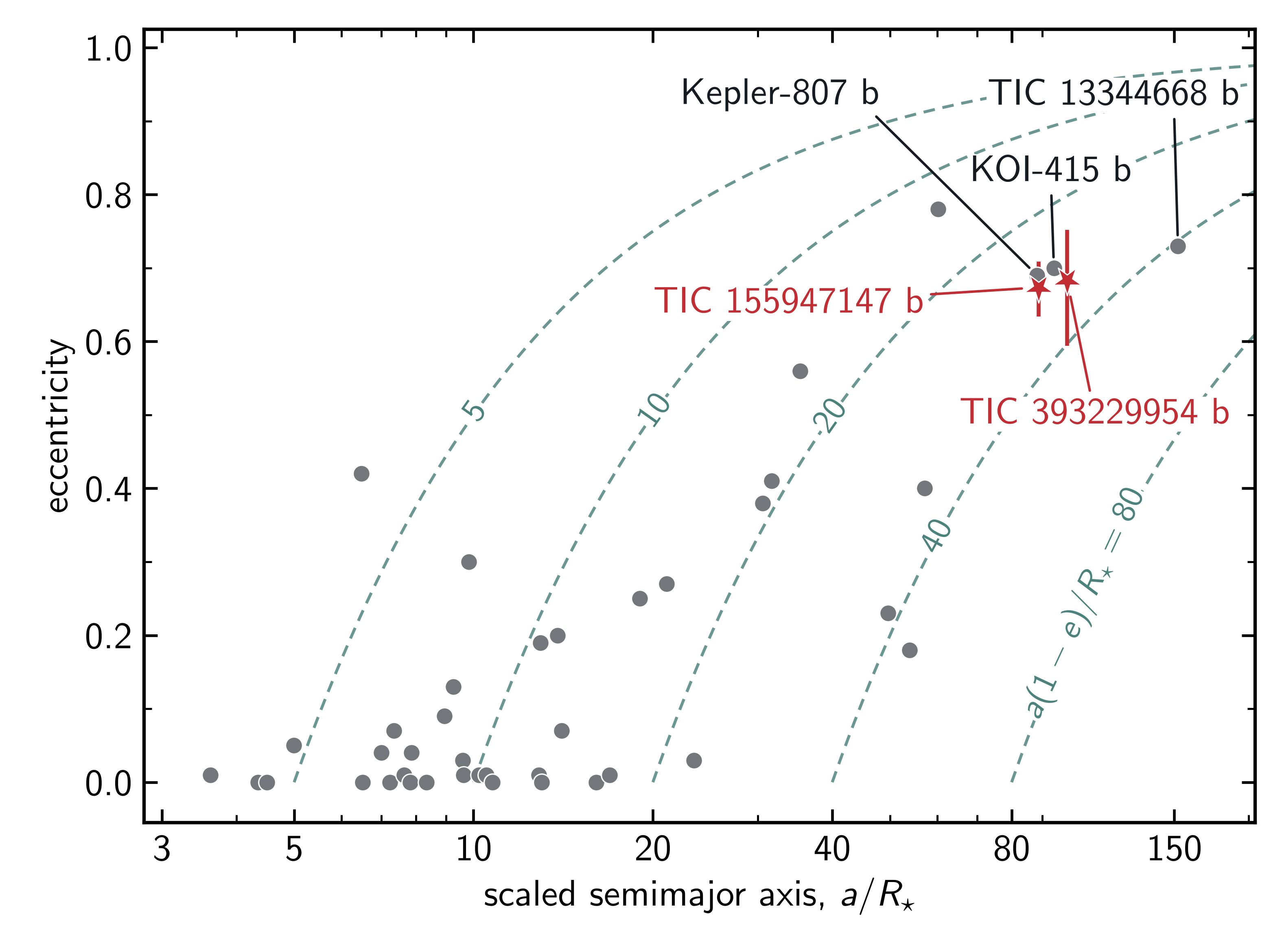}
\vspace{-0.8cm}
\caption{Orbital eccentricity versus scaled semimajor axis for \planets (red stars) and the 42 transiting companions with nominal masses of 23--80 $M_{\rm Jup}$ orbiting AFGK stars in the compilation of \citet{HewittCarmichael2026} (gray circles). The dashed curves indicate constant periastron distances in units of stellar radius.}
\label{fig:eccentricity}
\end{figure}

\section{Joint orbital analysis}\label{sec:joint}

Encouraged by the agreement among the three
independent datasets, we jointly
modeled the \textit{TESS} photometry
and the \textit{Gaia} astrometry and RVs,
assuming each star has a single
dark companion on a Keplerian orbit.
We modeled the astrometry and RVs using \texttt{romeo} \citep{Espinoza-Retamal2026} and the transits using \texttt{batman} \citep{Kreidberg2015}. We adopted a quadratic limb-darkening law, parameterized as
suggested by \citet{Kipping2013}.
We modeled correlated photometric noise with a Mat\'ern-3/2 Gaussian process whose hyperparameters were determined from the out-of-transit data. We allowed the apparent transit depth to vary between sectors to account for differences in dilution and photometric extraction.

We adopted log-uniform priors on 
orbital period (1--$10^4$~days),
companion mass (0.003--$2000\,M_{\rm Jup}$),
and the companion-to-star radius ratio
(0.001--0.5),
and uniform priors on
eccentricity (0--0.98),
argument of periastron (0--2$\pi$),
and mean anomaly at the reference epoch
(0--2$\pi$).
We restricted the inclination sampling to transiting configurations,
and included all retained {\it TESS} data
in the photometric likelihood, thereby penalizing
models for predicting unobserved transits.
To preserve an isotropic-orientation prior, for each trial orbit, we weighted the likelihood by the probability that the companion would transit if its orbit were randomly oriented.
We computed posterior distributions and Bayesian evidences using \texttt{dynesty} \citep{Speagle2020}.

Figures~\ref{fig:tic393229954} and~\ref{fig:tic155947147} show the joint fits, and Table~\ref{tab:parameters} gives
the system parameters. 
The companion masses,
$59.0^{+8.0}_{-7.2}$
and $63.9^{+5.0}_{-4.7}\,M_{\rm Jup}$,
are both above the 
empirical boundary of
approximately $23\,M_{\rm Jup}$ 
separating giant planets and BDs \citep{Segransan2026}.
The posterior probabilities of exceeding $80\,M_{\rm Jup}$ are only 0.75\% and 0.13\%, respectively. Both companions are
therefore securely identified as BDs
on eccentric orbits.
The joint fits also constrain the 
orbits' three-dimensional orientations,
although a twofold ambiguity remains
in the orbital inclination (slightly
above or below $90^\circ$).

We also checked on the effects of two
of our earlier choices: 
we tried including the previously discarded
portion of the {\it TESS} Sector 50 data, using three alternative photometric extractions (Section~\ref{sec:tess}), and we tried
excluding the RV measurements potentially
affected by spectral deblending (Section~\ref{sec:gaia}).
In both cases, we obtained orbital parameters
consistent with our primary analysis.

\section{Discussion and conclusions}\label{sec:discussion}

The two newly discovered BDs have similar
masses and periods, and are among the widest-orbiting transiting BDs known. Within the sample of transiting
$23$--$80\,M_{\rm Jup}$ companions around AFGK stars compiled by \citet{HewittCarmichael2026},
only three have $a/R_\star > 80$ (see Figure~\ref{fig:eccentricity}):
Kepler-807~b \citep{Dalba2024}, 
TIC~13344668~b \citep{Subjak2026}, and KOI-415~b \citep{Moutou2013}. 
The two BDs described in this paper
increase the number to five.

At periastron, the separations of these five BDs
from their host stars range from 27 to 41 stellar
radii, far enough to suggest that
the eccentricities have not been
significantly lowered by tidal dissipation (Figure~\ref{fig:eccentricity}).
Curiously, all five of these companions
have orbital eccentricities close
to 0.7, with values ranging from 0.67 to
0.73.  
Although eccentric orbits are somewhat
over-represented in transit surveys
because of their enhanced geometric
transit probabilities \citep[e.g.,][]{Barnes2007}, this effect by itself would not
single out eccentricities near 0.7.

Assuming the BDs and their host stars have the same age,  the solar-metallicity, non-irradiated Sonora Red Diamondback models \citep{Davis2025} predict radii of approximately $0.77$ and $0.82\,R_{\rm Jup}$ for \planetA and \planetB, respectively. The former agrees well with the measured radius of $0.799^{+0.097}_{-0.052}\,R_{\rm Jup}$.  In the latter case, the grazing transit geometry allows such a wide range of radii that a comparison with theory is not meaningful at this point.

Both systems are attractive targets
for ground-based follow-up observations.
With RV semiamplitudes of 
approximately 4~km~s$^{-1}$,
relatively few spectroscopic 
observations should suffice to improve
upon the determinations of companion masses
and eccentricities.
Additional transit photometry would improve the radius measurements, particularly for TIC~155947147~b.

In summary, we identified two highly eccentric, 
long-period transiting BDs and determined their orbits using space-based observations
in three different modalities.
The availability of \textit{Gaia}
epoch astrometry
and RVs has opened up the possibility
of determining the masses and
three-dimensional orbits of companions
for which \textit{TESS} only records
one or two transits.

\section*{Acknowledgements}

J.I.E.-R.\ acknowledges support from the Heising-Simons Foundation 51 Pegasi b Fellowship.
C.L.\ acknowledges support from a Natural Sciences and Engineering Research Council of Canada (NSERC) Postgraduate Scholarship.

This work includes data collected with the TESS mission, obtained from the MAST data archive at the Space Telescope Science Institute (STScI). Funding for the TESS mission is provided by the NASA Explorer Program. STScI is operated by AURA, Inc., under NASA contract NAS 5–26555.

This work has made use of data from the European Space Agency (ESA) mission Gaia (\url{https://www.cosmos.esa.int/gaia}), processed by the Gaia Data Processing and Analysis Consortium (DPAC, \url{https://www.cosmos.esa.int/web/gaia/dpac/consortium}). Funding for the DPAC has been provided by national institutions, in particular the institutions participating in the Gaia Multilateral Agreement.

We are pleased to acknowledge that the work reported in this paper was substantially performed using Princeton Research Computing resources at Princeton University, which is a consortium of groups led by the Princeton Institute for Computational Science and Engineering (PICSciE) and the Office of Information Technology’s Research Computing.

The authors declare the use of generative AI during manuscript preparation. OpenAI's GPT-6 Astra was used under human supervision to assist with literature review, code development, data analysis, scientific writing, and proofreading. All AI-generated content was reviewed and verified by the authors, who take full responsibility for the scientific content and final manuscript.

\section*{Data Availability}

All data used in this work are publicly available.
The \textit{TESS} data are available in the Mikulski Archive for Space Telescopes.
The \textit{Gaia} data are available in the Gaia Archive.

\bibliographystyle{mnras}
\bibliography{references} 

\bsp	
\label{lastpage}
\end{document}